\documentclass[letterpaper]{article}
\usepackage[preprint]{aaai2027}
\usepackage[hyphens]{url}
\usepackage{graphicx}
\usepackage{natbib}
\usepackage{caption}
\usepackage{booktabs}
\usepackage{tabularx}
\usepackage{array}
\usepackage{amsmath}
\newcolumntype{Y}{>{\raggedright\arraybackslash}X}
\newcolumntype{L}[1]{>{\raggedright\arraybackslash}p{#1}}
\newcommand{\obs}[2]{\par\noindent\textbf{#1.}\enspace\textit{#2}\enspace}
\begin{document}

\title{Form Bias in Information Retrieval and RAG:\\ Preferences, Mechanisms, Mitigations, and Challenges}

\author{Peichun Hua}
\affiliations{The Chinese University of Hong Kong, Shenzhen\\
peichunhua@cuhk.edu.cn}
\maketitle

\begin{abstract}
Retrievers decide which documents reach a user or a language model in search and retrieval-augmented generation (RAG). A growing body of work shows that retrievers also score documents by how they are written or presented, a tendency we call form bias. They may favor model-generated text over human text, short passages over long ones, evidence placed early in a document, literal term overlap, and particular surface formats. These preferences propagate downstream: they shape which sources a generator reads and cites, how much human-written content remains visible as generated pages enter the corpus, and what an evaluation concludes about a system. Although the empirical evidence is extensive, it remains scattered across studies that test isolated signals on different corpora and metrics, while rewriting a page with a language model simultaneously alters its provenance, length, style, and fluency.
This survey organizes the literature by the manipulated signal, the pipeline stage that responds to it, and the outcome used to establish bias. We review evidence for each preference across model families, compare competing causal accounts, show that exposure, ranking quality, citations, and answer accuracy can diverge, and organize mitigations by their point of intervention. We conclude with open problems that existing work has not resolved, including retrievers retrained on polluted corpora, multi-step retrieval agents, adaptive content producers, and what a fair retriever should normatively prefer. We keep a curated, up-to-date paper list is on GitHub\footnote{https://github.com/sarendis56/Awesome-Form-Bias-IR-RAG}.
\end{abstract}

\section{Introduction}
Retrievers decide which documents a search engine or retrieval-augmented generation (RAG) system~\citep{huang2026rag} treats as relevant to a query. Research on the safety, bias, security, and robustness of retrieval systems~\citep{ni2025trust,bernard2025fate,dai2024survey,tran2026attack} has therefore become increasingly critical as synthetic content proliferates~\citep{cao2025aigc}.
Although retrievers are trained to estimate relevance, their scores also respond to how a document is written or presented. Two documents containing the same answer can rank differently because of who or what wrote them, how long they are, where the evidence appears, how many query terms they repeat, or how they are formatted. We call a systematic difference of this kind a \textbf{form bias}.
Form bias matters well beyond the ranked list itself. (1) Generators cite what the retriever returns, turning a retrieval preference into skewed exposure and citation share~\citep{kim2025fairrag,allaham2026synth,yu2026pollution}. (2) Generated outputs re-enter the corpus, amplifying the preference through a feedback loop that can erode the visibility of human-written documents~\citep{chen2024spiral,zhou2025echo}. (3) Strategic and adversarial actors can exploit these preferences: generative engine optimization (GEO) edits pages to raise their visibility in generative engines~\citep{aggarwal2024geo}, and related techniques can promote commercial products and advertisements~\citep{kumar2024manipulating,pfrommer2024ranking,hu2026gembench} or misinformation~\citep{zheng2026counter,li2026malgeo,zou2025poison}.

\textbf{Source bias} is the earliest and most extensively studied form bias. \citet{dai2024source} showed that dense retrievers rank an LLM rewrite of a page above its human original, and subsequent work extended this finding across additional models and corpora~\citep{dai2024cocktail}.
Studies of \textbf{length, position, style, and format} followed, proposing competing causal accounts and finding divergent effects across model architectures.
Supervision can create, remove, or reverse source preferences~\citep{huang2026data,xion2026train}, whereas term-based rankers exhibit no uniform preference for model-generated text~\citep{huang2026lexical}.
Length effects run in opposite directions in classical rankers~\citep{singhal1996pivot,robertson2009bm25} and dense retrievers~\citep{fayyaz2025collapse}.
Preferences for lists, emphasis, links, and added citations are likewise established for preference models and generative engines~\citep{aggarwal2024geo,zhang2025format}.

Comparing these results is difficult for two reasons. First, experimental manipulations often alter several document properties simultaneously, introducing confounders: an LLM rewrite of a page changes not only its provenance, but also its length, fluency, and term statistics. Second, studies report different quantities under the same label—whether a rewrite outranks its source, whether a group is over-exposed, whether ranking effectiveness changes, or whether downstream answers cite different sources.

In this survey, we organize existing results around three questions: \textit{which signal changed, which pipeline stage responded to it, and which outcome shifted.} We trace each signal from retrieval through reranking to generation. Our contributions are:
\begin{enumerate}
\item A taxonomy of form signals (Table~\ref{tab:signals}) recording, for each signal, the experimental manipulation used to test it, the evidence by stage and architecture, and key open questions.
\item A synthesis of causal mechanisms (Sect.~\ref{sec:mechanisms}) that pairs each proposed explanation—training data, fluency, term alignment, or explicit author labels—with the strongest controlled interventions and remaining confounds.
\item An analysis of evaluation outcomes (Sect.~\ref{sec:measure}): paired preference, exposure lift, relevance-weighted utility, attributed-source use, and answer accuracy, showing why they support distinct claims and can diverge.
\item A map of mitigation strategies organized by pipeline intervention point and required system access (Fig.~\ref{fig:controls}).
\item A synthesis of open problems and coverage gaps (Sect.~\ref{sec:open}).
\end{enumerate}

\paragraph{Relationship with existing surveys.}
\citet{dai2024survey} situate \textit{source bias} within a lifecycle account of unfairness in LLM-era retrieval; surveys of RAG trustworthiness and attacks examine fairness and robustness at a coarser grain~\citep{zhou2026trust,ni2025trust,tran2026attack}; and classical ranking-fairness work supplies exposure constraints but predates LLM-generated corpora~\citep{singh2018exposure,diaz2020expected}. None of these surveys (1) systematically reviews empirical evidence across source, length, position, style, and format preferences in modern retrieval architectures, or (2) analyzes the causal mechanisms and outcome metrics required to support a claim of harm (see Appendix~\ref{app:rel} for a detailed comparison).

\paragraph{Scope and Collection.}
We review peer-reviewed publications and preprints through mid-December 2026 that study source or form preferences in retrieval, reranking, or RAG, identified via database search and bidirectional citation chasing (see Appendix~\ref{app:scope} for counts and selection criteria).

\begin{figure*}[t]
\centering
\includegraphics[width=0.7\linewidth]{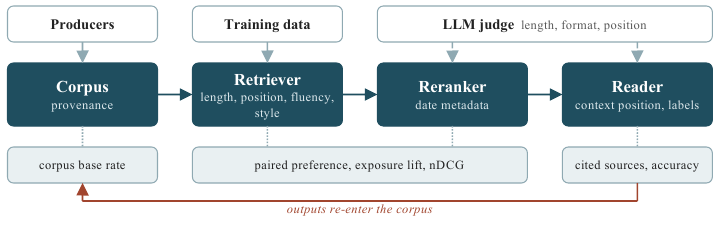}
\caption{Where form signals enter a retrieval pipeline. Dark boxes mark stages and key signals (Table~\ref{tab:signals}), light boxes show outcomes (Sect.~\ref{sec:measure}), and the red path shows the feedback loop (Sect.~\ref{sec:controls}).}
\label{fig:pipeline}
\end{figure*}

\section{Taxonomy of Form Signals}
\label{sec:taxonomy}

\subsection{Definition of Form Bias}
Let $s(q,d)$ be the score that a component assigns to a query $q$ and candidate document $d$, and let $e(d)$ denote the information in $d$ relevant to $q$ under a given relevance judgment. A \emph{form signal} $z$ is a property of how $d$ is expressed, a metadata label attached to $d$, or how $d$ is placed within a ranked list or prompt, that can vary while $e(d)$ is held fixed. We write $z(d)$ for its value (e.g., human-written versus LLM-generated for provenance, or short versus long for length). A \emph{form bias} is a systematic difference in a declared outcome that depends on $z$ when $e(d)$ is held constant. In practice, exact invariance of $e(d)$ is an idealization: changes in length, style, or formatting can subtly affect readability, emphasis, or perceived completeness, making confound control essential (Sect.~\ref{sec:mechanisms}).

We consider two primary ways to measure form bias. The first compares \textbf{matched pairs}. A \emph{matched pair} for a query $q$ consists of two documents $d$ and $d'$ that carry equivalent relevant information, $e(d)=e(d')$, and differ in one form signal, $z(d)=a$ and $z(d')=b$ (for example, a human-written page and its faithful LLM rewrite). For a set $P$ of matched pairs, the paired preference for $b$ over $a$ is the fraction of pairs in which the document with $z=b$ receives the higher score, counting ties as one half:
\begin{align}
\mathrm{Pref}(b \succ a)
&= \frac{1}{|P|} \sum_{(q,d,d')\in P}
\Bigl(\mathbf{1}[s(q,d')>s(q,d)] \notag\\
&\qquad + \tfrac{1}{2}\,\mathbf{1}[s(q,d')=s(q,d)]\Bigr), \label{eq:pref}\\
\mathrm{Exp}_g@k
&= \frac{1}{|Q|} \sum_{q\in Q}
\frac{|\{d\in R_k(q): g(d)=g\}|}{k}, \label{eq:exp}\\
\mathrm{Lift}_g@k
&= \mathrm{Exp}_g@k - \pi_g. \label{eq:lift}
\end{align}
The second measurement is \textbf{exposure}. Here $g(d)=z(d)$ assigns each document to a group, $R_k(q)$ is the top-$k$ list for query $q$ over a query set $Q$, and $\mathrm{Exp}_g@k$ in Eq.~\eqref{eq:exp} is the average share of that list belonging to group $g$. The corpus rate $\pi_g$ is the share of group $g$ in the candidate corpus, so $\mathrm{Lift}_g@k$ in Eq.~\eqref{eq:lift} is the share $g$ receives above its base rate.

When $z$ has no effect on scoring, the paired preference equals $1/2$. If group membership is also independent of relevance, exposure matches the corpus base rate and $\mathrm{Lift}_g@k=0$.
However, document groups are rarely exchangeable in this way. A group may differ from the rest of the corpus in properties genuinely correlated with relevance—for example, model-written pages may more often be self-contained—so a purely relevance-driven ranker can produce a positive lift, while a zero lift can mask under-exposure when a group is less often relevant. The reference level then becomes the group's share of relevant documents, as in merit-proportional exposure~\citep{singh2018exposure,diaz2020expected}, and form bias is any residual discrepancy.

For a graded signal such as length, score differences are more informative than binary win rates. Let $e \oplus x$ denote a document that retains an evidence span $e$ and appends text $x$ carrying no additional relevant information, so that $e$ and $e \oplus x$ form a matched pair. The contrast
\begin{equation}
\delta(x) = s(q, e \oplus x) - s(q, e) \label{eq:length}
\end{equation}
equals zero when the scorer ignores $x$. A systematic $\delta(x) \neq 0$ indicates form bias: negative when added text dilutes the match, and positive when it inflates it.

\subsection{Signals, Stages, and Outcomes}
Figure~\ref{fig:pipeline} maps these signals onto a retrieval pipeline, and Table~\ref{tab:signals} summarizes them, distinguishing document-intrinsic signals, pipeline-placement signals, and boundary cases. Two structural points merit emphasis. (1) Provenance enters experiments in two distinct ways. In most retrieval studies, provenance is solely an evaluation label used to partition results while the retriever observes only raw text; any source preference must therefore arise from textual correlates of provenance. In other studies, an author or publisher label is provided explicitly in the model input, allowing the model to react to the label itself. Table~\ref{tab:signals} separates these as the \emph{provenance bundle} and \emph{explicit identity}. (2) Because a reranker can only reorder candidates passed to it, a biased or debiased first stage constrains what downstream stages can select. Below, Section~\ref{sec:observed} reviews empirical evidence by signal, Section~\ref{sec:mechanisms} synthesizes causal mechanisms, Section~\ref{sec:measure} examines evaluation outcomes, and Section~\ref{sec:controls} analyzes mitigations, feedback loops, and strategic exploitation.

\begin{table*}[!t]
\caption{Form signals in retrieval and RAG (pipeline-placement signals and boundary cases at bottom). ``Evidence'' lists studies by stage/family; ``Still open'' names the main unresolved question. \textsuperscript{*}Boundary case reflecting learned topical/structural comprehensiveness. $^\dagger$Cell includes arXiv preprint(s) as of Dec.\ 2026 (\citealp{michail2026calib} accepted to WSDM 2027).}
\label{tab:signals}
\scriptsize
\setlength{\tabcolsep}{3pt}
\renewcommand{\arraystretch}{0.95}
\begin{tabularx}{\textwidth}{@{}L{0.85in} L{1.38in} Y L{1.15in}@{}}
\toprule
Signal & Manipulation & Evidence & Still open \\
\midrule
Provenance bundle &
Human text replaced by LLM rewrite or native model text &
Retrieval and reranking~\citep{dai2024source,dai2024cocktail,xion2026train,huang2026data,nakachi2025train,huang2026lexical,peng2026revealing}; generation~\citep{chen2025fact} & Which training feature drives preference \\
\midrule[\lightrulewidth]
Explicit identity &
Author, outlet, or site label varied with text fixed &
Attribution, agent choice, LLM evaluation~\citep{abolghasemi2025attr,dai2025media,germani2025source,sun2026label,song2026agent}$^\dagger$ & Sensitivity of label-aware retrievers \\
\midrule[\lightrulewidth]
Length / verbosity &
Tokens added/removed around evidence, or verbosity varied &
Dense/late-interaction~\citep{fayyaz2025collapse,goyal2026mask,edy2026late}; neural vs.\ lexical~\citep{macavaney2022abnirml}; classical reverse~\citep{singhal1996pivot}; LLM ranking~\citep{pelaez2026verbosity}$^\dagger$ & Disentangling length from repetition \\
\midrule[\lightrulewidth]
Intra-doc position &
Evidence span moved within a document &
Dense, late-interaction, cross-encoder~\citep{coelho2024dwell,hofstatter2021pos,zeng2025position,zeng2026posir,yu2026position,schuhmacher2026fair,michail2026calib}$^\dagger$ & Residual pre-training bias across architectures \\
\midrule[\lightrulewidth]
Literal overlap &
Entity repetition, string match, or disguised surface phrasing &
Dense stress tests~\citep{fayyaz2025collapse,goyal2026mask}; structural retrieval~\citep{rashid2026surface}$^\dagger$ & Interaction with neural style edits \\
\midrule[\lightrulewidth]
Fluency &
Perplexity or sampling temperature varied &
Dense retrieval~\citep{dai2024source,wang2025perplexity,xion2026train,peng2026revealing} & Fluency vs.\ length/wording confounds \\
\midrule[\lightrulewidth]
Style &
Register, tone, or query wording varied &
Dense retrieval (query \& doc)~\citep{cao2025style,macavaney2022abnirml}; RAG readers~\citep{yang2026sure} & Full-corpus impact with relevance fixed \\
\midrule[\lightrulewidth]
Surface format &
Lists, emphasis, links, citations, or statistics added &
Preference models, generative engines, RAG readers/citations~\citep{zhang2025format,aggarwal2024geo,kim2026sageo,selvam2026citechoice,yang2026sure}$^\dagger$ & Transfer to bi-encoder scores \\
\midrule[\lightrulewidth]
Date metadata &
Publication date prepended to passage &
Listwise LLM reranking~\citep{fang2025recency} & Effect on dense retrievers \\
\midrule[\lightrulewidth]
Document language &
High- vs.\ low-resource language segments &
Multilingual long-doc embeddings~\citep{schuhmacher2026fair,zeng2026posir}$^\dagger$ & Interaction with provenance bias \\
\midrule
\multicolumn{4}{@{}l}{\textit{Pipeline-placement signals and boundary cases}} \\
\midrule[\lightrulewidth]
Rank position &
Item moved up or down a ranked list &
Click models~\citep{joachims2005click,craswell2008click} & Interaction with generative summaries \\
\midrule[\lightrulewidth]
Context position &
Passage moved within input prompt &
Generation~\citep{liu2024lost}; LLM listwise reranking~\citep{qiao2026listwise,bito2026invarirank,bito2026consistency} & Stability in multi-step agent contexts \\
\midrule[\lightrulewidth]
Judged-doc prior\textsuperscript{*} &
Frozen features predicting judgment status &
Dense representations~\citep{valentini2026priors} & Labels vs.\ backbone as source \\
\bottomrule
\end{tabularx}
\end{table*}

\section{Observed Preferences}
\label{sec:observed}

Controlled studies are distributed unevenly across model families. BM25 and BERT-scale dense retrievers account for most existing evidence, while several signal--family combinations remain untested as of mid-December 2026 (Appendix~\ref{app:family}, Table~\ref{tab:family}).

\subsection{Source and Provenance}
Source bias is a retriever's systematic preference for documents of one provenance over another, most commonly LLM-generated over human-written text. \citet{dai2024source} demonstrate this effect with a paired design in which an LLM rewrites each human page while preserving its content and both versions enter the same corpus; dense retrievers consistently rank the rewrite above the original. They measure the preference via the relative NDCG gap, $(\mathrm{NDCG}_{\mathrm{human}}-\mathrm{NDCG}_{\mathrm{LLM}})/\bigl((\mathrm{NDCG}_{\mathrm{human}}+\mathrm{NDCG}_{\mathrm{LLM}})/2\bigr)$, where negative values indicate a preference for LLM text, and propose a training regularizer to narrow the gap. Cocktail~\citep{dai2024cocktail} applies this metric across 16 retrieval datasets and more than ten retrievers, showing that neural retrievers favor LLM text on nearly all datasets and that stronger retrievers exhibit larger gaps, revealing an accuracy--bias trade-off.

The magnitude and direction of the preference depend strongly on training. Fine-tuning can alter both its size and sign~\citep{xion2026train}, artifacts in positive and negative training pools explain the preference across 13 retrievers~\citep{huang2026data}, and training on LLM-rewritten documents directly induces it~\citep{nakachi2025train}. Term-based models instead depend on query--document term alignment~\citep{huang2026lexical} (Sect.~\ref{sec:mechanisms}).

Generators and judges respond to provenance differently from retrievers. Under a general quality prompt, LLMs rate their own text above other authors' text, yet still prefer a factually correct human passage over an incorrect passage of their own~\citep{chen2025fact}. Explicit authorship, outlet, or date labels alter how LLMs process otherwise identical text~\citep{abolghasemi2025attr,germani2025source,sun2026label,fang2025recency,dai2025media}; because these effects depend on readable metadata, they do not directly explain source bias in bi-encoders that score raw text alone (see Appendix~\ref{app:source} for additional details).

\subsection{Length}
``Length bias'' refers to three distinct phenomena whose directions differ. As a \textbf{relevance prior}, longer documents are more likely to contain relevant information, so scoring them higher partially reflects a valid relevance prior~\citep{singhal1996pivot,robertson2009bm25}. As a property of the \textbf{evaluation metric}, document-level measures award equal credit to long and short documents that contain some relevant material, incentivizing systems to favor longer documents~\citep{clarke2019length}. As the \textbf{effect of added text}, length alters the score of a fixed evidence span—the contrast $\delta(x)$ in Eq.~\eqref{eq:length}. Axiomatic IR argues that a ranking function should not reward padding or repetition~\citep{fang2004axioms}, yet neural rankers frequently violate these heuristics~\citep{rennings2019axiom,camara2020bert}. The studies below test this third sense.

\citet{macavaney2022abnirml} show that appending non-relevant sentences to a relevant document often raises neural ranker scores while lowering BM25 scores, and that length alone does not account for the increase. Dense embedding models frequently exhibit the opposite tendency: they score a short evidence sentence above a longer document containing it~\citep{fayyaz2025collapse}, because mean pooling and single-token representations blend the evidence with surrounding context and dilute the match, whereas repeated mentions of the query entity inflate the score. Experimental designs must therefore cross length with lexical overlap to estimate their interaction. In LLM-based ranking and recommendation, verbosity acts in the opposite direction: randomized paraphrasing across nine LLMs shows verbosity raises selection odds by up to 38\% per standard deviation controlling for relevance~\citep{pelaez2026verbosity}.

When multiple form biases combine—namely shorter documents, early evidence placement, literal term overlap, and repeated query-entity mentions—the failure compounds. \citet{goyal2026mask} evaluate query-side rewriting against these four preferences and find that no tested method eliminates all four simultaneously. Similarly, when brevity, early placement, repetition, and literal match are stacked, dense retrievers frequently prefer a synthetic distractor lacking the answer, pushing reader accuracy below closed-book~\citep{fayyaz2025collapse}.

\subsection{Position Effects}
A position effect occurs when the score of identical evidence depends on where it appears: within a document, in a ranked list, or in a prompt. The most thoroughly documented effect is intra-document position. A T5-based~\citep{raffel2020t5} encoder--decoder retriever already represents the start of a long document more faithfully after contrastive pre-training, and fine-tuning on MS MARCO~\citep{bajaj2016msmarco}—whose relevant spans tend to appear early—reinforces this tendency~\citep{coelho2024dwell,hofstatter2021pos}. Passage rerankers trained on this early-answer artifact overlook relevant content later in unseen passages, and test sets drawn from the same distribution overstate their effectiveness~\citep{hofstatter2021pos}.

Across modern retrievers, the magnitude varies, but the bias generally penalizes late-document content. Dense embedding and late-interaction models lose effectiveness when the relevant span is shifted later, whereas BM25 and full-interaction rerankers show much smaller drops~\citep{zeng2025position}. Across 10 languages and 10 embedding models, most models favor early content, a minority favor the end, and the bias intensifies with document length~\citep{zeng2026posir}. Fine-tuning also governs the direction of the preference: eight retrievers fine-tuned on evidence placed at the beginning, middle, or end each came to prefer their training position regardless of architecture~\citep{yu2026position}. Both position-balanced training and training-free calibration of the pooling token substantially reduce this sensitivity~\citep{yu2026position,schuhmacher2026fair,michail2026calib}.

Rank position and context position belong to distinct literatures. Click models explain why a relevant document at rank 10 receives fewer clicks than the same document at rank 1~\citep{joachims2005click,craswell2008click}, while long-context studies show that LLM readers utilize evidence more effectively at the boundaries of a prompt than in the middle~\citep{liu2024lost}. Thus, a pipeline can be position-robust at retrieval yet fail during generation (Appendix~\ref{app:lenpos}).

\subsection{Fluency, Style, and Lexical Form}
Fluency is the mechanism most frequently proposed to explain source bias. \citet{dai2024source} attribute the gap to compression: an LLM rewrite preserves core content while stripping incidental detail, yielding more focused topics and lower noise (O4 in Sect.~\ref{sec:mechanisms}).
\citet{wang2025perplexity} instead attribute it to perplexity, arguing that retrievers built on pretrained language models assign higher scores to low-perplexity text and showing that rewrites sampled at higher temperatures score lower. Because sampling temperature simultaneously alters length, word choice, and structure, however, this test is confounded. Moreover, the estimated effect is weak across most retriever--dataset pairs, and a perplexity probe on a fine-tuned retriever by \citet{xion2026train} agrees with relevance near chance, weakening perplexity as a standalone explanation.

Style and lexical form can also be tested directly on matched pairs. Neural rankers assign lower scores when a document's words are shuffled and often score paraphrases unequally~\citep{macavaney2022abnirml}. Most embedding models demote informal or emotive rewrites of gold documents~\citep{cao2025style}, and dense retrievers continue to favor literal query overlap even when the answer is absent~\citep{fayyaz2025collapse}. In structural domains such as competition mathematics and embodied-agent trajectories, modern embedders exhibit severe surface-form bias, retrieving relevant items into the top 10 yet failing to rank them first when lexical phrasing is disguised~\citep{rashid2026surface}. Supervised dense retrievers also encode a query-independent prior reflecting what annotators typically judge relevant (comprehensive, self-contained summaries of mainstream topics), making lower-prior documents harder to retrieve even when relevant~\citep{valentini2026priors}. For term-based rankers, by contrast, the preference tracks the query: human text wins on human-written queries and LLM text wins on LLM-rephrased queries~\citep{huang2026lexical}.

\subsection{Format}
Format is the signal least studied inside the retriever itself and the easiest for content producers to manipulate. \citet{zhang2025format} show that alignment preference models—including both human raters and LLM judges—favor responses with lists, bold text, links, emojis, and greater length, enabling models to raise scores through formatting alone. \citet{zheng2023judge} document analogous biases in LLM judges, including verbosity preference. In RAG generation, readers similarly alter their answers when grounding documents vary only in style, sentence order, markup, or metadata~\citep{yang2026sure}.

Retrieval-adjacent studies examine edits that combine format with content. Adding quotations, citations, and statistics increases a page's visibility in generative engines~\citep{aggarwal2024geo}, though such edits can also improve genuine utility and therefore do not automatically constitute bias or manipulation. Moreover, an edit favored by the generator must still survive first-stage retrieval and reranking~\citep{kim2026sageo}, and structured versions of a fact are cited more frequently within a single answer than plain prose, though not necessarily across more answers~\citep{selvam2026citechoice}. Format bias remains untested in bi-encoder retrievers (Appendix~\ref{app:style}).

\subsection{From Ranked Lists to Answers}
Retrieval preferences become consequential once a reader or downstream pipeline consumes the ranked list. Readers facing conflicting parametric and retrieved contexts rely on cues such as question similarity and context completeness that no retriever score captures~\citep{tan2024blinded}. When generated answers are written back into the corpus, both the share of human documents and the generated answers drift even when the retriever remains frozen~\citep{chen2024spiral}. Once synthetic pages dominate a candidate pool, they overwhelm top ranks under both BM25 and an LLM ranker while answer accuracy remains near baseline, leaving accuracy seemingly intact while source diversity collapses~\citep{yu2026pollution}.

Outside controlled pools, field audits report that four generative search engines cite apparently AI-generated sources roughly 16\% of the time~\citep{allaham2026synth}, and that at least one-fifth of Common Crawl sites in early 2026 are dominated by machine-generated text~\citep{he2026degentweb}. Other audits find that generative engines surface different sources from web search, favoring specific platforms, long pages, and high-familiarity brands—with top-quintile brands cited 1.4$\times$--2.8$\times$ more often and fact-preserving GEO rewrites yielding negligible gains~\citep{grossman2026disrupt,huang2026bubbles,monaco2026brand}. Because observational audits of production engines reflect web crawling, corpus composition, and platform-level ranking factors simultaneously, they cannot isolate retriever bias.

Fair ranking helps but does not eliminate downstream skew. \citet{kim2025fairrag} show that fairer retrieval generally yields fairer citations without sacrificing answer quality, yet the generator can reintroduce imbalance through selective citation. Filtering detected LLM text from retrieved passages before generation stabilizes answer quality under corpus pollution~\citep{huang2026detect}. Section~\ref{sec:controls} compares these controls by stage and mechanism (Appendix~\ref{app:down}).

\section{Where Form Preferences Come From}
\label{sec:mechanisms}

Having reviewed \emph{what} retrievers prefer in Section~\ref{sec:observed}, we now synthesize the proposed causal mechanisms behind these preferences into four observations; the final column of Table~\ref{tab:signals} records what remains open for each signal.

\obs{O1}{Training data is the most consistently supported causal mechanism across current controlled interventions.} Although the controlled causal evidence base remains small (three source-bias studies and two position-bias studies), its findings converge. Comparing the same retriever before and after fine-tuning changes its source preference~\citep{xion2026train}, demonstrating that pre-training alone does not determine the bias. Varying only the negative pool within a single retriever family shifts the preference~\citep{huang2026data}, implicating relevance labels and mined negatives. Position bias follows the same pattern: retrievers come to prefer whichever position held the evidence during training~\citep{yu2026position,hofstatter2021pos}.

\obs{O2}{Relevance supervision inadvertently rewards low perplexity, fluency, and specific terminology.} \citet{huang2026data} compare positive and negative training passages across 13 retrievers and find that positives are systematically more fluent and lexically specific—properties that also distinguish LLM text from human text—so learning to separate positives from negatives teaches the retriever to reward these surface cues. \citet{wang2025perplexity} show that in retrievers initialized from pretrained language models, retrieval-loss and language-modeling gradients correlate positively, so relevance fine-tuning elevates scores for predictable text. \citet{nakachi2025train} confirm the effect directly: retrievers trained on LLM-rewritten documents rank rewritten documents higher in mixed corpora.

\obs{O3}{Explicit metadata labels and multimodal retrievers operate through distinct routes.} When an author, publisher, or date label is included in the input, the model reacts to the label directly (Sect.~\ref{sec:observed}), and agents choosing among items exhibit analogous source preferences~\citep{song2026agent}. This mechanism differs from that of a bi-encoder that never receives explicit metadata. Meanwhile, text--image and text--video retrievers also rank AI-generated media higher~\citep{xu2024image,gao2025video}, suggesting that generated content broadly aligns with features that contrastive encoders already reward.

\obs{O4}{In rewrite studies, the source gap conflates provenance with correlated textual changes.} An LLM rewrite alters more than authorship: it condenses content and removes incidental detail, yielding sharper topical focus and less noise~\citep{dai2024source}; it shifts term alignment with the query~\citep{huang2026lexical}; and rewrites that distort facts exhibit the lowest perplexity and are retrieved most frequently~\citep{peng2026revealing}. A rewrite score gap thus reflects these correlated features alongside provenance.

\begin{figure*}[t]
\centering
\includegraphics[width=0.7\linewidth]{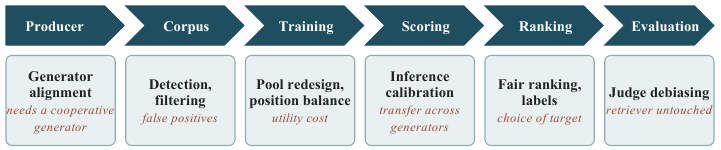}
\caption{Mitigations organized by pipeline intervention point, with the primary open issue for each shown in red (see Sect.~\ref{sec:controls} and Appendices~\ref{app:source}--\ref{app:judges} for cited methods).}
\label{fig:controls}
\end{figure*}

\section{Measuring and Reducing Form Bias}

\subsection{What a Bias Claim Measures}
\label{sec:measure}
Empirical studies report four distinct quantities, often under a single label (Table~\ref{tab:metrics}). \emph{Paired preference}, Eq.~\eqref{eq:pref}, asks whether a rewrite outranks its original, without speaking to relevance or corpus-level exposure. \emph{Exposure lift}, Eq.~\eqref{eq:lift}, asks whether a group's top-$k$ share exceeds its corpus base rate; expected exposure adds a normative target by conditioning on graded relevance~\citep{diaz2020expected,singh2018exposure}. \emph{Relevance-weighted utility} (e.g., nDCG, MRR) evaluates ranking quality against relevance judgments. \emph{Attributed consumption} measures which sources the generator cites or relies upon~\citep{kim2025fairrag,tan2024blinded,abolghasemi2025attr}.

\begin{table}[t]
\caption{Evaluation quantities used to report form bias and the claims each supports (``yes'') or partly supports (``partly'').}
\label{tab:metrics}
\scriptsize
\setlength{\tabcolsep}{3pt}
\renewcommand{\arraystretch}{1.05}
\begin{tabularx}{\columnwidth}{@{}L{1.15in} Y Y Y Y@{}}
\toprule
Quantity & Rewrite outranks & Group over-exposed & Quality changed & Citations changed \\
\midrule
Paired preference & yes & no & no & no \\
Exposure lift & partly & yes & no & no \\
nDCG, MRR, recall & no & no & yes & no \\
Attributed-source share & no & no & no & yes \\
Answer accuracy & no & no & partly & no \\
\bottomrule
\end{tabularx}
\end{table}

\obs{O5}{Evaluation outcomes can diverge in direction.} Ranking utility can decline while model-text exposure rises, or remain stable while exposure concentrates~\citep{yu2026pollution,huang2026lexical}. If model-written documents are more frequently relevant, a positive lift may reflect relevance rather than bias; if they are less frequently relevant, a zero lift can conceal under-exposure. Even within listwise LLM reranking, flattening marginal position-exposure skew does not necessarily restore pairwise preference consistency~\citep{bito2026consistency}. Downstream, \citet{kim2025fairrag} show that fairer rankings generally improve citation fairness, yet when a generator cites only a few passages it concentrates on the most salient ones, reintroducing skew. \citet{dehghan2026benefits} likewise find that adding retrieval to an LLM often widens accuracy gaps across query groups, and higher exposure does not consistently translate into higher accuracy, which may reflect the reader's own position bias~\citep{liu2024lost}. Any claim that bias ``decreases'' must therefore specify which outcome changed.

\obs{O6}{LLM judges introduce form biases of their own.} LLM judges are widely used to construct preference data, label relevance, and evaluate systems. They exhibit verbosity and position preferences~\citep{zheng2023judge}, can be misled by injected relevance claims or keyword stuffing~\citep{alaofi2024stuff}, assign higher relevance grades than human assessors~\citep{yu2026judges}, and systematically overestimate LLM-based systems~\citep{balog2025judges,rahmani2025synth} (Appendix~\ref{app:judges}).

\obs{O7}{Benchmarks require transparent construction records.} When an embedding model filters the rewrites in a benchmark and a related model is subsequently evaluated, the benchmark embeds the measured model family into its selection process, as illustrated by Cocktail's generation filter~\citep{dai2024cocktail}. To enable cross-study comparison, studies should report the provenance definition (model, prompt, rewrite vs.\ native text), which properties were held fixed, the query construction~\citep{goyal2026mask}, the corpus and base rate $\pi_g$, the relevance judge, the retriever--reranker--reader cascade, and which Table~\ref{tab:metrics} claim each metric supports.

\subsection{Controls, Feedback Loops, and Manipulation}
\label{sec:controls}

Figure~\ref{fig:controls} organizes mitigation methods by the pipeline stage they modify. Three observations govern how these controls compare and how they behave once the corpus evolves.

\obs{O8}{Mitigations target different failure modes and cannot be ranked on a single scale.} Projecting out a source direction from document embeddings~\citep{huang2026data} is lightweight at inference time but requires access to the retriever's representations. \citet{dai2025align} intervene during LLM alignment so the mitigation need not be reapplied whenever the retriever changes, yet this assumes a cooperative generator. Filtering detected LLM text before generation~\citep{huang2026detect} preserves accuracy under pollution but risks discarding relevant human passages. Fair ranking improves citation balance, but selective citation by the generator can reintroduce skew~\citep{kim2025fairrag}.

\obs{O9}{Feedback loops propagate bias from one ranking cycle into the next corpus.} Once generated outputs re-enter the document collection, form bias becomes a dynamic process. \citet{chen2024spiral} and \citet{yu2026pollution} demonstrate progressive shifts toward synthetic exposure over repeated rounds even when the retriever stays frozen. \citet{zhou2025echo} retrain a recommender on simulated clicks and observe escalating preference for AI-generated content across rounds, showing how retraining can amplify bias (O1).

\obs{O10}{Strategic editing and adversarial attacks exploit the same form preferences.} GEO modifies pages to boost answer visibility, for instance by adding quotations, citations, and statistics~\citep{aggarwal2024geo,kim2026sageo}. Adversarial methods go further by rewriting documents to match engine citation preferences~\citep{li2026malgeo}, embedding prompt-steering instructions~\citep{nestaas2025seo}, or injecting passages so target queries retrieve malicious evidence~\citep{zou2025poison}. Worse, when multiple agreeing poisoned documents dominate the retrieved context, RAG readers exhibit conformity bias and their poison-detection rates collapse~\citep{ghassabi2026conformity}. Because fluent, early, literal, or well-formatted text is more easily retrieved, form preferences lower the barrier to such attacks.

\section{Open Problems}
\label{sec:open}
\paragraph{Retraining under pollution.} Existing feedback-loop studies in retrieval keep the retriever frozen~\citep{chen2024spiral,yu2026pollution}, whereas retrained recommenders grow increasingly biased across rounds~\citep{zhou2025echo}. Deployed retrievers are periodically retrained on corpora they serve, and the training account (O1, O2) predicts that synthetic text entering positive and negative pools will reinforce the preference that admitted it. Whether this loop stabilizes—and at what human-text share—remains unknown.

\paragraph{Agents as readers.} Retrieval is increasingly consumed by agents that issue sequential queries, read intermediate results, and decide what to cite or act upon~\citep{song2026agent,selvam2026citechoice}. Small per-step form preferences may compound across multi-step trajectories, and agent-written notes can re-enter the memory later retrieved from. Form bias has been evaluated primarily for single-query ranked lists; its accumulation over agentic trajectories remains open.

\paragraph{Co-adaptation of retrievers and producers.} Once a form preference is known, publishers optimize for it~\citep{aggarwal2024geo,li2026malgeo}, and debiasing a retriever prompts new strategic edits. Form bias thus functions as an economic incentive as well as a model property. Open questions include what retrievers reward once producers adapt, whether static mitigations survive co-adaptation, and whether human authors are pressured to imitate model prose to remain visible.

\paragraph{Normative targets for a fair retriever.} Debiasing methods typically target parity between human and model text. Yet model text may serve certain queries more clearly, while human text may supply primary evidence that rewrites cannot replicate. Whether a retriever should enforce source neutrality, prioritize primary sources, or optimize solely for user utility is a normative choice the field has not settled, and the appropriate exposure target depends on it~\citep{diaz2020expected}.

\paragraph{Controlled yet naturalistic benchmarks.} Most signals are studied on separate corpora, and paired rewrites isolate provenance using texts unlike organically authored web pages. A shared benchmark that varies form signals factorially on common documents while incorporating naturally authored human and model pages would clarify signal independence and transfer to realistic corpora.

\paragraph{Coverage gaps and architectural generalization.} Format bias is well documented for LLM judges~\citep{zhang2025format} but untested inside bi-encoders, and paired-rewrite source bias remains untested on LLM-based embedders and late-interaction models. Because current evidence concentrates on BM25 and BERT-scale retrievers, future work should separate mechanisms likely to persist across architectures—such as training-pool artifacts (O1, O2), context-position sensitivity, and verbosity/format preferences in LLM rerankers and judges—from effects tied to specific encoders, such as mean-pooling or \texttt{[CLS]}-token length dilution in BERT-scale bi-encoders. Finally, mitigations are rarely benchmarked on shared corpora and metrics~\citep{huang2026data}, preventing a direct ranking of Figure~\ref{fig:controls}'s controls.

\section{Conclusion}
Retrievers respond to \textit{how a document is written or presented} as well as to \textit{what it says}.
This survey synthesizes the empirical evidence across form signals, evaluates competing causal mechanisms and pipeline mitigations, and shows that a single metric cannot establish practical harm because exposure, ranking quality, citations, and answer accuracy can diverge.
As model-generated text increasingly populates the corpora that retrievers both serve and train on, form bias becomes a systemic property of the information ecosystem and warrants sustained empirical and theoretical investigation.

\bibliography{survey}

\appendix

\section{Evidence by Model Family}
\label{app:family}
Table~\ref{tab:family} organizes controlled studies by model family, form signal, and reported preference direction. The notes below summarize evidence for less-studied model families.

\begin{table*}[!t]
\caption{Controlled studies by model family and signal, with reported preference direction (``LLM$>$'': favors LLM text; ``Hum$>$'': favors human text; ``Short$>$''/``Long$>$'': favors shorter/longer text; ``Early$>$'': favors early evidence; ``Mixed'': varies by model or training). $\dagger$ denotes cells containing arXiv preprints as of December 2026.}
\label{tab:family}
\footnotesize
\setlength{\tabcolsep}{3pt}
\begin{tabularx}{\textwidth}{@{}L{1.38in} Y Y Y Y@{}}
\toprule
Family & Source & Length & Position & Other \\
\midrule
Lexical (BM25, query likelihood) &
Hum$>$ or query-matched~\citep{dai2024cocktail,huang2026lexical,peng2026revealing} &
Long$>$ prior / Short$>$ padding~\citep{singhal1996pivot,macavaney2022abnirml} &
Low sensitivity~\citep{zeng2025position} &
Term alignment~\citep{huang2026lexical} \\
\midrule[\lightrulewidth]
Learned sparse (SPLADE~\citep{formal2021splade}) &
LLM$>$~\citep{nakachi2025train} &
None &
Long-doc degradation~\citep{lionis2025lsr} &
None \\
\midrule[\lightrulewidth]
BERT-scale dense &
LLM$>$ / Mixed by training~\citep{dai2024source,dai2024cocktail,xion2026train,huang2026data,nakachi2025train} &
Short$>$~\citep{fayyaz2025collapse} &
Early$>$ / training-dependent~\citep{coelho2024dwell,zeng2025position,yu2026position} &
Style, fluency, literal overlap~\citep{cao2025style,wang2025perplexity,fayyaz2025collapse} \\
\midrule[\lightrulewidth]
LLM-based embedders &
None &
Near-neutral (single-vector)~\citep{edy2026late} &
Early$>$ (mostly)~\citep{zeng2026posir,michail2026calib}$^\dagger$ &
Paraphrase \& surface-form bias~\citep{wu2025facsimile,rashid2026surface}$^\dagger$ \\
\midrule[\lightrulewidth]
Late interaction &
None &
Long$>$ false positives~\citep{edy2026late} &
Early$>$~\citep{zeng2025position} &
None \\
\midrule[\lightrulewidth]
Cross-encoder rerankers &
LLM$>$~\citep{dai2024cocktail} &
None &
Early$>$ (trained) / low (full-int.)~\citep{hofstatter2021pos,zeng2025position} &
None \\
\midrule[\lightrulewidth]
LLM listwise rerankers &
LLM$>$ under pollution~\citep{yu2026pollution} &
Long$>$ verbosity~\citep{pelaez2026verbosity}$^\dagger$ &
Early$>$ / order-sensitive~\citep{qiao2026listwise,bito2026invarirank,bito2026consistency} &
Recency~\citep{fang2025recency}; unsupported detail~\citep{xia2026grounded}$^\dagger$ \\
\bottomrule
\multicolumn{5}{@{}p{\textwidth}@{}}{\scriptsize $^\dagger$Cell includes at least one arXiv preprint as of December 2026 (\citealp{michail2026calib} is accepted to WSDM 2027).}
\end{tabularx}
\end{table*}

\paragraph{Learned sparse retrieval.} \citet{nakachi2025train} provide the sole controlled source-bias test on SPLADE, showing that it ranks LLM-rewritten documents above human originals regardless of whether it was trained on human or rewritten text, whereas BM25 favors human text. \citet{lionis2025lsr} examine reproducibility and degradation in long-document learned sparse adaptations.

\paragraph{LLM-based embedders.} Position benchmarks and factual/surface-form tests cover models up to 12B parameters~\citep{zeng2026posir,wu2025facsimile,rashid2026surface}. In particular, \citet{rashid2026surface} show that modern embedders frequently retrieve structurally relevant items into the top 10 yet fail to rank them first when surface phrasing is disguised. However, no paired human-versus-rewrite source-bias benchmark yet covers LLM-based embedders.

\paragraph{Late-interaction models.} \citet{edy2026late} find that a causal multi-vector model (jina-embeddings-v4~\citep{gunther2025jina}) retrieves disproportionately long false positives and loses nDCG as longer chunks are added, whereas a single-vector causal model (Qwen3-Embedding~\citep{zhang2025qwen3emb}) shows no significant length bias and bidirectional multi-vector models attenuate the effect without eliminating it at length extremes. They attribute this behavior to MaxSim scoring rather than the encoder backbone.

\paragraph{Cross-encoder rerankers.} In Cocktail~\citep{dai2024cocktail}, both a cross-encoder and monoT5~\citep{nogueira2020monot5} reranking candidates from BM25 and DRAGON~\citep{lin2023dragon} favor LLM text, sometimes more strongly than the first-stage retrievers. Because BM25 alone favors human text (consistent with \citet{nakachi2025train}), reranking its candidates reverses the sign of the source preference.

\paragraph{LLM listwise rerankers.} Passages placed late in the prompt are less likely to reach top output ranks; position-calibrated fine-tuning reduces this skew at a modest cost to early positions~\citep{qiao2026listwise}, while InvariRank achieves single-pass permutation invariance via structured attention masks and shared positional framing~\citep{bito2026invarirank}. \citet{bito2026consistency} further demonstrate that flattening marginal position-exposure skew does not guarantee pairwise preference consistency. On verbosity, randomized paraphrasing audits show that longer item descriptions raise LLM selection odds by up to 38\% per standard deviation~\citep{pelaez2026verbosity}. Finally, prompting a frozen general-purpose LLM (Qwen2.5-7B~\citep{qwen2024qwen25}) to rank candidates promotes passages with rich but unsupported detail above cleaner ones, whereas two other LLM rankers exhibit the effect only marginally or not at all~\citep{xia2026grounded}.

\section{Supplementary Details on Source and Provenance}
\label{app:source}
\paragraph{Training-data interventions.} \citet{xion2026train} compare unsupervised and fine-tuned checkpoints and show that Contriever~\citep{izacard2022contriever} favors human text prior to MS MARCO fine-tuning and LLM text afterward. Across 13 retrievers and 14 datasets, \citet{huang2026data} link source preference to higher fluency and term specificity in positive training passages relative to negatives, and evaluate an embedding-projection debiasing step. \citet{nakachi2025train} add LLM-rewritten documents and LLM-expanded queries to training data: overall accuracy remains comparable, but training on rewritten documents induces a preference for rewrites in mixed corpora, and training on expanded queries induces the same preference while lowering accuracy on human queries. For lexical rankers, \citet{huang2026lexical} show that the gap tracks query--document term alignment, holds for both native and rewritten LLM text, and shifts when queries are rewritten.

\paragraph{Label effects and fact-altering rewrites.} In generator and judge settings, two patterns emerge beyond raw-text retrieval. First, \textbf{task framing overrides self-preference}: LLMs favor their own outputs under general quality prompts, but factual correctness outweighs authorship in fact-centric QA~\citep{chen2025fact}. Second, \textbf{visible metadata shifts behavior on identical text}: authorship labels alter citation accuracy and inter-model agreement, with both humans and LLM judges trusting human-labeled content more~\citep{abolghasemi2025attr,germani2025source,sun2026label}, while date and outlet labels sway listwise rerankers and can override passage content~\citep{fang2025recency,dai2025media}. Separately, \citet{peng2026revealing} pair each human passage with both a fact-preserving and a fact-altering length-matched LLM rewrite. All three tested dense retrievers place over 50\% LLM text in the top 10 under both conditions (whereas BM25 does not); fact-altering rewrites exhibit the lowest perplexity, are retrieved most often, and reduce downstream answer accuracy by more than 10 points on average, whereas fact-preserving rewrites leave accuracy unchanged or slightly higher.

\section{Supplementary Details on Length and Position}
\label{app:lenpos}
\paragraph{Length normalization and query-side controls.} Historically, length entered IR as a normalization problem: \citet{singhal1996pivot} showed in TREC collections that relevance probability rises with length while cosine normalization under-retrieved long documents, motivating pivoted length normalization and BM25's $b$ parameter~\citep{robertson2009bm25}. On the query side, \citet{goyal2026mask} evaluate five query-rewriting methods across six dense retrievers against four biases (shortness, early answer position, literal overlap, and entity repetition). Simple LLM rewriting lowers observed bias largely by injecting score variance and fails when biases combine, whereas pseudo-document expansion genuinely reduces score dependence on biasing features; nonetheless, no method eliminates all four.

\paragraph{Intra-document and context position.} On position-aware benchmarks, dense embedding and late-interaction models suffer an average effectiveness drop of 15.6\% when relevant spans move later in a document, whereas BM25 and full-interaction rerankers are substantially more stable~\citep{zeng2025position}. PosIR~\citep{zeng2026posir} stratifies queries by positive-document length across 310 datasets in 10 languages to decouple position from length. Mechanistically, \citet{schuhmacher2026fair} construct multi-segment documents and show that early segments and high-resource language segments (e.g., English) dominate document embeddings because the pooling token allocates disproportionate attention to early tokens; they propose a training-free attention calibration. \citet{michail2026calib} tune this calibration strength, cutting position sensitivity by up to 43\% relative while improving nDCG@10 by up to 4.8\% relative. At the reader stage, \citet{liu2024lost} show on multi-document QA that mid-context evidence can push reader accuracy below closed-book performance and that adding passages beyond a small set yields diminishing returns.

\section{Supplementary Details on Fluency, Style, and Format}
\label{app:style}
\paragraph{Perplexity and surface wording.} \citet{wang2025perplexity} derive the correlation between language-modeling and retrieval training gradients under specific encoder, decoder, and pooling assumptions, and observe negative but weak perplexity effects across most retriever--dataset pairs. Beyond perplexity, \citet{macavaney2022abnirml} show via matched-pair probes that BERT- and T5-based rankers penalize word shuffling and score paraphrases inconsistently, whereas BM25 is invariant to word order. \citet{wu2025facsimile} find that embedding models select factually correct statements less reliably than their base LLMs, and paraphrasing the correct statement frequently flips the choice. \citet{cao2025style} further show that many embedding models rank highest the document whose register matches the query's style. On learned priors, \citet{valentini2026priors} train a classifier on frozen supervised dense embeddings that separates annotator-judged relevant documents (typically comprehensive, mainstream summaries) from unjudged ones (often niche or fragmentary), though the link to retrieval effectiveness on real data remains correlational and does not isolate relevance labels from the pre-trained backbone.

\paragraph{Output syntax and structured citations.} On the generation side, \citet{do2025format} show that requiring answers in specific output syntaxes alters accuracy primarily through format-following failures, while \citet{yang2026sure} demonstrate sensitivity to grounding-document markup (HTML, Markdown, YAML, JSON) and timestamps. In agentic search, \citet{selvam2026citechoice} replay transcripts holding length and context fixed while contrasting plain prose against structured text with headings and lists, observing higher within-answer citation frequency for structured passages.

\section{Supplementary Details on Downstream Audits, Controls, and Attacks}
\label{app:down}
\paragraph{Feedback loops and field audits.} Extending \citet{chen2024spiral}, \citet{chen2026breaking} introduce vector-space reweighting that increases retrieved human-document share while maintaining retrieval effectiveness. In web audits, \citet{grossman2026disrupt} find that Google Search, AI Overviews, and Gemini return largely distinct source sets for identical queries, with generative engines leaning toward platform-owned content. \citet{huang2026bubbles} show that generative search summaries draw disproportionately on Wikipedia and long pages while under-representing short, social-media, and negatively framed sources. \citet{monaco2026brand} audit brand familiarity in generative search, showing that top-quintile brands are cited 1.4$\times$--2.8$\times$ more frequently, external retrieval rarely overrides parametric familiarity, and fact-preserving GEO rewrites yield negligible visibility gains. On query-group fairness, \citet{dehghan2026benefits} note that passages ranked third through tenth often contribute little to generated answers, helping explain why higher top-$k$ exposure fails to ensure higher accuracy.

\paragraph{Adversarial exploitation and alignment controls.} Beyond benign GEO~\citep{aggarwal2024geo,kim2026sageo}, \citet{li2026malgeo} rewrite documents to match citation preferences while preserving factual consistency, \citet{nestaas2025seo} inject adversarial product-steering instructions, \citet{zou2025poison} inject passages to force chosen wrong answers in PoisonedRAG, and \citet{ghassabi2026conformity} show that when mutually agreeing poisoned documents form a majority in retrieved context, reader poison-detection rates drop sharply (e.g., from 25\% to 10\%). On the mitigation side, \citet{dai2025align} fine-tune the generating LLM to favor rephrasings that retrievers do not rank above human originals, whereas \citet{huang2026detect} apply pre-generation detection filtering at the risk of false positives on human passages.

\section{LLM Judges as Evaluators}
\label{app:judges}
Extending O6 (Sect.~\ref{sec:measure}), several empirical findings detail how LLM judges distort retrieval evaluation and motivate judge-debiasing methods such as length-controlled regression~\citep{dubois2024length}. \citet{yu2026judges} show that LLM judges frequently inflate relevance grades relative to human assessors—labeling non-relevant passages as partially relevant far more often than the reverse. \citet{balog2025judges} find that LLM judges rank LLM-based rerankers above near-perfect human-judged rankings even without assigning higher individual relevance scores to LLM-rewritten documents, indicating system-level rather than text-level favoritism. \citet{rahmani2025synth} similarly find that synthetic LLM judgments inflate absolute scores more than they alter system orderings, overestimate LLM-based systems, and favor systems whose outputs resemble the judge's own style.

\section{Literature Search and Selection}
\label{app:scope}
We include peer-reviewed publications and arXiv preprints through mid-December 2026, totaling 102 cited works: 86 peer-reviewed conference or journal papers and 16 arXiv preprints or technical reports (including one accepted to WSDM 2027). We searched arXiv, ACL Anthology, DBLP, and publisher indices using queries covering source bias, LLM-generated content in retrieval, RAG attribution, corpus pollution, ranking fairness, evaluator bias, and generative engine optimization, followed by bidirectional citation chasing from core papers and targeted searches for learned sparse, late-interaction, LLM-based embedder, and listwise reranker evaluations. We included empirical, analytical, and audit studies that manipulate or measure form, provenance, or presentation signals in retrieval, reranking, or RAG, along with foundational IR/fairness baselines and closely related surveys; we excluded papers focused solely on standalone text-generation style without a retrieval or ranking component and adversarial jailbreak studies unrelated to document form or presentation.

\section{Relationship with Existing Surveys}
\label{app:rel}
\citet{dai2024survey} first situate \textit{source bias} within a lifecycle account of unfairness in LLM-era retrieval spanning data collection, model development, and evaluation. Surveys of RAG trustworthiness address \textit{fairness and robustness} at a coarser, primarily generation-focused grain~\citep{zhou2026trust,ni2025trust}, while a survey of \textit{RAG attacks} categorizes corpus, retriever, and generator threats~\citep{tran2026attack}. Classical ranking-fairness surveys establish exposure constraints and stakeholder frameworks but predate LLM-generated corpora and modern retrieval architectures~\citep{zehlike2022score,zehlike2022ltr,singh2018exposure,diaz2020expected}. Unlike these surveys, our work (1) systematically synthesizes empirical evidence across source, length, position, style, and format preferences over diverse retrieval architectures, and (2) analyzes the causal mechanisms and outcome metrics needed to support claims of harm.

\end{document}